\documentclass[sigconf, screen, nonacm]{acmart}

\keywords{SAT solving, hardware acceleration, CDCL, memory wall, Boolean satisfiability}

\usepackage{algorithmic}
\usepackage{wrapfig}
\usepackage{textcomp}
\usepackage[font=small]{subfig}
\usepackage{pifont}
\usepackage{multirow}
\usepackage{makecell}
\usepackage{tabularx}

\graphicspath{{figures/}{charts/}}

\begin{document}

\title{Sattva: A Hardware-Algorithm Co-Designed SAT Solving Accelerator with Off-Chip Scalability}

\author{Huifeng Ke}
\affiliation{%
  \institution{University of California, Los Angeles}
  \city{Los Angeles}
  \state{CA}
  \country{USA}}
\email{jakeke@cs.ucla.edu}

\author{Michael Lo}
\affiliation{%
  \institution{University of California, Los Angeles}
  \city{Los Angeles}
  \state{CA}
  \country{USA}}
\email{milo168@g.ucla.edu}

\author{Justin Oh}
\affiliation{%
  \institution{University of California, Los Angeles}
  \city{Los Angeles}
  \state{CA}
  \country{USA}}
\email{justinoh4116@g.ucla.edu}

\author{Sihao Liu}
\affiliation{%
  \institution{University of California, Los Angeles}
  \city{Los Angeles}
  \state{CA}
  \country{USA}}
\email{sihao@cs.ucla.edu}

\author{Tony Nowatzki}
\affiliation{%
  \institution{University of California, Los Angeles}
  \city{Los Angeles}
  \state{CA}
  \country{USA}}
\email{tjn@cs.ucla.edu}

\author{Jason Cong}
\affiliation{%
  \institution{University of California, Los Angeles}
  \city{Los Angeles}
  \state{CA}
  \country{USA}}
\email{cong@cs.ucla.edu}

\renewcommand{\shortauthors}{Ke et al.}

\begin{abstract}
Boolean Satisfiability (SAT) solvers underpin verification, scheduling, and security, and hard problems can take years of CPU time.
Yet solvers improve by only 4.6\% per year on average, and their core algorithm, Conflict-Driven Clause Learning (CDCL), has remained unchanged for three decades, which makes it an ideal target for hardware specialization.
Still, CDCL runs only on single-threaded CPUs in practice: its fine-grained data dependencies preclude effective parallelization, and industrial problems demand off-chip memory that no prior complete CDCL accelerator supports.
Our insight is that these dependencies are structural, so custom hardware can parallelize CDCL safely with lightweight synchronization, while direct control over memory layout and prefetching hides the off-chip latency of CDCL's pointer chasing.
The resulting parallelism further unlocks algorithmic improvements that do not pay off on sequential processors.
We present Sattva, the first hardware-algorithm co-designed CDCL accelerator with off-chip scalability, and the first to run most of Kissat's search heuristics in hardware.
It propagates literals in parallel across cores and threads, learns from several conflicts per round, decides through a SAT-tailored priority queue, and selects MiniSat's or most of Kissat's search heuristics.
Built on an FPGA and measured at 206\,MHz, Sattva is \mbox{5--793$\times$} faster than each prior SAT accelerator on that accelerator's own benchmarks, and \mbox{3--454$\times$} faster than CPU solvers on them.
Per cycle, it does 6--8$\times$ as much search work as a CPU core.
Projected to 3\,GHz, it solves 49 of 100 randomly sampled SAT Competition 2026 instances, where MiniSat solves 22 and Kissat 36, and is 41$\times$ and 4$\times$ faster than them.
In Samsung 8\,nm, Sattva delivers 13$\times$ Kissat's performance per mm$^2$ of CPU.
\end{abstract}

\maketitle

\section{Introduction}

\begin{figure}[t]
  \centering
  \setlength{\unitlength}{\columnwidth}\divide\unitlength by 234
  \newcommand{\figcite}[1]{{\fontsize{4.6}{4.6}\sffamily\color{black!65}\def\citenumfont{\sffamily}\cite{#1}}}
  \begin{picture}(234,86)
    \put(0,0){\includegraphics[width=\columnwidth]{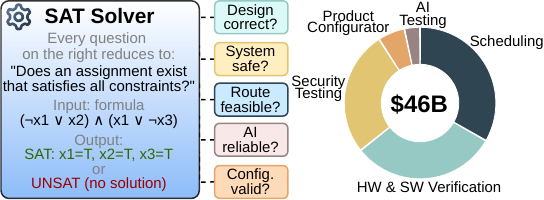}}
    \put(192.33,79.65){\makebox(0,0)[l]{\figcite{fbi_aitesting2025}}}
    \put(149.91,68.09){\makebox(0,0)[]{\figcite{mrfr_configurator2024}}}
    \put(137.06,40.44){\makebox(0,0)[]{\figcite{gvr_pentest2024,imarc_malware2025}}}
    \put(218.07,63.58){\makebox(0,0)[]{\figcite{marketus_logistics2024}}}
    \put(233.00,11.30){\makebox(0,0)[r]{\figcite{credence_asicvv2025,dataintelo_formalverif2025,vmr_swverif2024}}}
  \end{picture}
  \Description{Diagram illustrating the importance of the shared CDCL core across SAT solvers.}
  \caption{SAT solving powers a multi-billion-dollar industry.}
  \label{fig:importance}
\end{figure}

Boolean Satisfiability (SAT), the first problem proven NP-complete \cite{cook71}, is central to automated reasoning~\cite{audemard02, massacci00, sebastiani2009automated}, circuit verification~\cite{backes08, marques00, smith05}, FPGA routing~\cite{nam99, gijoon02, gijoon01, fraisse16, wood97}, program synthesis~\cite{ahlgren13, srivastava2010satisfiability}, and quantum computing compilation~\cite{lin23wan, lin22, tan22, tan21, tan20}---\allowbreak these problems uphold a multi-billion-dollar industry (Figure~\ref{fig:importance}).

A Boolean formula (Figure~\ref{fig:importance}) in conjunctive normal form (CNF) is a conjunction ($\land$) of clauses, each of which is a disjunction ($\lor$) of \textbf{literals}, and each literal is either a variable or its negation.
A CNF clause is \emph{satisfied} if it has at least one true literal.
The SAT problem asks whether there exists an assignment to each variable (either true or false) such that all clauses (the formula) evaluate to true.
Conflict-Driven Clause Learning (CDCL)~\cite{grasp96, grasp99, bs97}, introduced in 1996, outlines the standard approach to SAT solving.
CDCL repeats a loop of five phases. It guesses a variable assignment (\emph{decision}), and checks its consequences (\emph{propagation}) through the clause database. When a contradiction arises, it analyzes the conflict to learn a new clause (\emph{clause learning}), removes redundant literals from it (\emph{minimization}), and backtracks (\emph{backtracking}).

\begin{figure}[t]
  \centering
  \raisebox{-0.5\height}{\includegraphics[width=0.5\columnwidth]{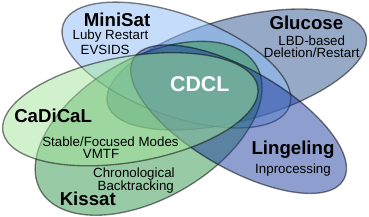}}%
  \hfil
  \raisebox{-0.5\height}{\includegraphics[width=0.5\columnwidth]{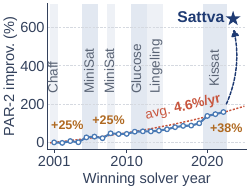}}
  \caption{Major SAT solvers share the same CDCL core, differing only in surrounding heuristics (left). Because the core has remained unchanged for three decades, performance has improved little, requiring accelerators to bridge the intrinsic CDCL efficiency gap (right).}
  \label{fig:solver_venn}
\end{figure}

Since its introduction, CDCL has been the algorithmic core used by top SAT solvers for three decades, as shown in Figure~\ref{fig:solver_venn}.
While the heuristics layered on top continue to evolve, they do so around the same CDCL loop and underlying data structures.
This stability makes CDCL an ideal target for hardware specialization. 
The SAT Museum~\cite{satmuseum} shows a big improvement in solver performance over 30 years, but finds that ``the yearly improvement is mostly rather slow, except for performance jumps in some years,'' arguably every 3 to 5 years.
On its data, the winning solvers improve by 4.6\% per year on average from 2001 to 2022 (Figure~\ref{fig:solver_venn}, right).
Meanwhile, hard problems still demand enormous computation.
Solving the Boolean Pythagorean triples problem took about 4 CPU years~\cite{pythagorean16}, Schur number five over 14 CPU years~\cite{schur18}, and the empty hexagon problem 17,300 CPU hours~\cite{hexagon24}.
Sattva instead accelerates the enduring CDCL core, while keeping pace with heuristic advances.

\textbf{Challenge 1: Accelerating CDCL.}
Today, no hardware acceleration paradigm exists for the CDCL core itself.
Every competitive solver executes CDCL on a single thread.
CDCL's irregular, dependency-heavy memory accesses stall the solver and offer no bulk data parallelism.
That is also why no complete, standalone GPU SAT solver is competitive.
The key to accelerating CDCL is to separate the \emph{stable CDCL core} from the rapidly evolving heuristics and to exploit the structural parallelism within.
For example, when multiple variables are assigned, we can parallelize determining the consequences of each variable's assignment (\emph{variable-level}) on the clauses (\emph{clause-level}) that contain it.
Custom hardware can also accelerate the other phases and overlap them. For example, backtracking can start while the learned clause is still being minimized.
CPUs cannot exploit this parallelism because context switching and cache coherence overheads outweigh the modest gains.

\textbf{Insight 1:} With sufficient specialized support for parallelism, a hardware accelerator not only does several times a CPU core's work per cycle but also unlocks algorithmic improvements that do not pay off on sequential processors, such as learning from multiple conflicts (\emph{multi-learn}) to distill the best clause.
In software, analyzing multiple conflicts has little effect on run time~\cite{zchaff2004, oliveras2023multiconflict}, and our scheme slows down a multi-threaded CPU solver yet speeds up Sattva.\looseness=-1

\textbf{Challenge 2: Overcoming Race Conditions.}
Parallelism introduces correctness hazards.
If two clauses are checked asynchronously, they can race to assign the same variable.
General-purpose synchronization primitives (locks, atomics) are too costly for the fine granularity at which these hazards arise.

\textbf{Insight 2:} By identifying the data hazards specific to CDCL, Sattva uses lightweight mechanisms to resolve hazards and unleash significant performance benefits.

\textbf{Challenge 3: Irregular, Dependent Memory Access at Scale.}
Real industrial SAT problems with millions of variables and clauses require off-chip memory, but CDCL's irregular, dependent memory accesses create a severe latency bottleneck when data resides off chip.
That prior hardware CDCL accelerators~\cite{gulati08, gulati09, safar11, sathard19, sataccel, verisat} sidestep this challenge by storing all data in SRAM renders them unscalable by design.
Consider a variable that is assigned: CDCL must first read all clauses that contain it, read the variables that each clause contains, and read the assignment of every variable in each involved clause to evaluate whether it is satisfied. 
Each read depends on the result of the previous one, forming a pointer-chasing chain where CDCL stalls while waiting for off-chip memory.
There remains a gap between CDCL parallelism and off-chip scalability.

\textbf{Insight 3:} A memory system co-designed with CDCL's data structures hides off-chip latency without bounding the formula size.
Each structure gets its own cache with a port per client, so hundreds of threads can chase pointers at once.
Links stored inside the structures let prefetches run ahead of the chain.
No on-chip structure grows with the formula, so only off-chip memory bounds its size.\looseness=-1

Building on these insights, we present Sattva, the hardware-algorithm co-designed accelerator for SAT solving. With a \textbf{general CDCL core}, programmable heuristics, and capacity bounded only by off-chip memory, it lays a \textbf{foundation for SAT accelerators on real workloads}, and its parallelism opens a \textbf{design space of algorithms that pay off only in hardware}, such as multi-conflict learning.
Sattva makes six key contributions:
(i)~A cycle-accurate characterization to tackle the challenges of designing a parallel CDCL architecture.
(ii)~A safe, out-of-order propagation architecture that parallelizes along both variable and clause dimensions, with lightweight synchronization derived from our identification of the algorithm-level race conditions.
(iii)~Multi-learn, which makes learning from multiple conflicts pay off through parallel learn lanes and a gated multi-commit policy.
(iv)~A pipelined priority queue that scales to off-chip memory, removing the bottleneck that parallel propagation exposes.
(v)~A scalable memory system co-designed with CDCL: per-structure caches with SAT-specific features, compact watchlists with lazy clause deletion, and hint-driven prefetching.
(vi)~A heuristic layer that runs MiniSat's search heuristics or most of Kissat's on the same architecture, making Sattva the first accelerator to run heuristics from a state-of-the-art solver. This allows fair comparisons with prior accelerators and the best CPU solver, and shows that new heuristics need only small hooks.\looseness=-1

\section{Background}
\label{sec:background}

\begin{figure}[t]
  \centering
  \includegraphics[width=\columnwidth]{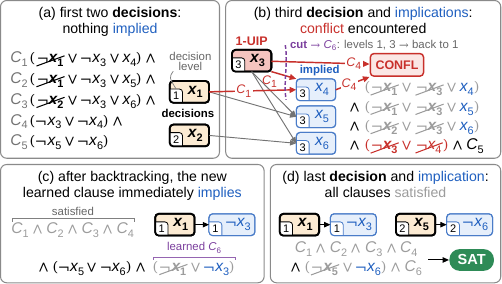}
  \caption{CDCL solving example. (a)~After two decisions, propagation finds no new assignments. (b)~The third assignment turns $C_1$--$C_3$ unit and $C_4$ conflicting. (c)~$C_6$ is learned; backtracking to level~1 then implies $\lnot x_3$. (d)~Final state, all clauses satisfied.\looseness=-1}
  \label{fig:cdcl_example}
\end{figure}

\textbf{The CDCL Loop.}
CDCL works like exploring a maze.
At each fork, it guesses which way to turn (\emph{decision}) and walks the corridors that turn forces (\emph{propagation}).
A dead end (\emph{conflict}) signals that some turns were wrong, so it works out which turns share the blame and writes a note to never combine them again (\emph{clause learning}, with \emph{minimization} keeping the note short). It then retraces its steps just enough to take the other turn at the blamed fork (\emph{backtracking}).
We now make each phase precise with the example in Figure~\ref{fig:cdcl_example}.

A \emph{decision} picks an unassigned variable and guesses it true or false.
Heuristics differ, but most give each variable an \emph{activity}, \emph{bump} it when the variable takes part in a conflict, and decide the most active unassigned variable through a priority queue.
Every assignment is pushed onto the \emph{trail}, a stack holding the current partial assignment in order.
Each decision opens a new \emph{decision level}, containing the assignments deduced from the decision.
In Figure~\ref{fig:cdcl_example}a, the solver decides $x_1{=}\text{T}$ at level~1.

\emph{Propagation} uses each new assignment to infer further assignments.
The solver checks only the clauses containing the negation of each new assignment, since only those move closer to false.
If a checked clause has one unassigned literal and the rest false, it is \emph{unit}: its remaining literal must be true, so the clause \emph{implies} that assignment and is recorded as its \emph{reason}.
Any newly implied assignments are also propagated until nothing new is implied or some clause turns entirely false, a \emph{conflict}. At this point, the turns taken cannot all stand.
In~(a), deciding $x_1{=}\text{T}$ falsifies $\lnot x_1$ in $C_1$ and $C_2$, but both keep two unassigned literals, so nothing is implied. Deciding $x_2{=}\text{T}$ at level~2 likewise implies nothing.
In~(b), deciding $x_3{=}\text{T}$ makes $C_1$--$C_3$ unit, implying $x_4{=}\text{T}$, $x_5{=}\text{T}$, and $x_6{=}\text{T}$. The implied $x_4$ falsifies $C_4$'s last literal, a conflict.
Assignments and their reasons form the \emph{implication graph}: each implied assignment receives an edge from the other assignments in its reason clause, that is, from whatever forced it.\looseness=-1

A conflict means that the few assignments feeding this dead end in the maze cannot hold together.
\emph{Clause learning} pinpoints that combination and bars future searches from repeating it by recording its negation as a new clause.
To determine the learned clause, the solver works backward through the implication graph: implied assignments are inferred, not chosen, so blame passes to the assignments that forced them.
Concretely, we start from the conflicting clause's literals and repeatedly resolve: the most recently implied literal at the current level is replaced by the literals of its reason clause to shift blame one implication-graph edge backward, while literals from earlier levels are kept as the context in which the mistake happened.
Resolution stops once a single current-level literal remains, the first unique implication point (1-UIP)~\cite{chaff01}: the chokepoint through which every route from the most recent turn to the dead end must pass.
In~(b), learning starts from $C_4$'s variables $\{x_3, x_4\}$, both at level~3. Resolving the more recent $x_4$ with its reason $C_1$ adds $x_1$ from level~1 and leaves $x_3$ as the only level-3 variable.
The 1-UIP literal always exists, as resolution can fall back to the decision literal itself, the level's first assignment from which all others followed.
The learned clause $C_6{=}(\lnot x_1 \lor \lnot x_3)$ is \emph{minimized} by deleting redundant literals~\cite{minimize09} (none here) and added to the clause database.
Minimization is identical to learning but done for the literals from the earlier levels.

The 1-UIP makes the learned clause immediately actionable:
the clause negates every blamed assignment, and all of them except the 1-UIP sit at earlier levels.
\emph{Backtracking} rewinds just far enough that the only variable unassigned in the learned clause is the 1-UIP.
The clause is then unit and immediately implies the 1-UIP's opposite, a deduction rather than a new guess.
Rewinding further would free one of those literals and lose the deduction; rewinding less would keep turns the conflict never depended on.
In~(c), the solver backtracks from level~3 to level~1, unassigning $x_2$ through $x_6$; $C_6$ implies $x_3{=}\text{F}$, and its propagation satisfies $C_1$--$C_4$.
Jumping over level~2, which never contributed to the conflict, makes the backtracking \emph{non-chronological}.

The loop of deciding and propagating then resumes.
In~(d), deciding $x_5{=}\text{T}$ makes $C_5$ unit, implying $x_6{=}\text{F}$. All clauses are satisfied and the solver reports SAT with the \textbf{final trail}: $[x_1{=}\text{T}@1,\allowbreak\; x_3{=}\text{F}@1,\allowbreak\; x_5{=}\text{T}@2,\allowbreak\; x_6{=}\text{F}@2]$.
A conflict at level~0 instead proves UNSAT: it arises from implications alone, with no turn left to undo, so the maze has no exit.

\begin{figure}[t]
  \centering
  \includegraphics[width=\columnwidth]{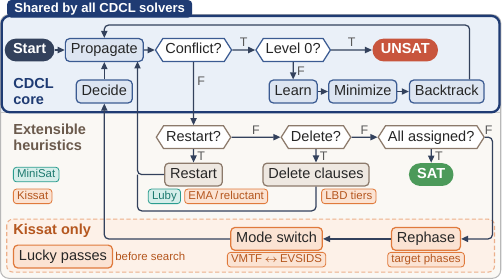}
  \Description{Flowchart showing the CDCL SAT solver control flow: propagation, decision, conflict learning, minimization, backtracking, restart, and clause deletion.}
  \caption{Control flow of a CDCL SAT solver.}
  \label{fig:cdcl_flow}
\end{figure}

Two periodic phases complete the CDCL loop (Figure~\ref{fig:cdcl_flow}).
A \emph{restart}~\cite{restart98} returns to the entrance but keeps every note, unwinding all assignments while retaining the learned clauses and solver states, which usually leads to another part of the maze. It can restart on a fixed schedule (Luby~\cite{luby93}) or adaptively by learned-clause quality, measured as the literal block distance (LBD)~\cite{audemard2009glucose}: the number of decision levels among a clause's literals.
\emph{Clause deletion} discards redundant notes barring the same search space. It tracks the activity of learned clauses to bound database growth~\cite{berkmin02}.

\textbf{Two-Watched Literal Propagation.}
The two-watched literal scheme~\cite{moskewicz2001chaff} has been used by all major SAT solvers~\cite{minisat, audemard2009glucose, biere2010lingeling, cadical2, kissat24} to reduce the work during propagation.
Since a clause can become neither unit nor conflicting if at least two of its literals are not false,
it chooses two literals per clause to watch.
At initialization, any two literals can be watched.
If either watched literal becomes false, it is swapped to a new unassigned literal.
Now, a clause only needs to be inspected when one of its two watched literals is assigned false.
For example, in Figure~\ref{fig:cdcl_example}, if $\lnot x_1$ and $\lnot x_3$ are watched in $C_1$ ($\lnot x_1 \lor \lnot x_3 \lor x_4$), propagating $\lnot x_4$ skips $C_1$.

It maintains a table mapping each literal to its \emph{watchlist}, which stores all clauses watching that literal.
Each watchlist entry (called a \emph{watcher}) contains a clause pointer and a \emph{blocker}, which caches another literal from the clause.
The blocker will be updated to the true literal when the clause is satisfied.
When a literal $p$ is assigned true, propagation fetches the watchlist of $\lnot p$ and iterates through its watchers.
If the blocker is true, the clause is satisfied and skipped.
Otherwise, the solver reads the full clause, reaching one of four outcomes: the clause is satisfied (update the blocker), the watch is \emph{swapped} to another unassigned literal, the clause is unit, or it is conflicting.\looseness=-1

For example, in Figure~\ref{fig:cdcl_example}, suppose each clause initially watches its first two literals (i.e., $C_1$ watches $\lnot x_1, \lnot x_3$).
When propagating $x_1$, the solver looks up the watchlist of $\lnot x_1$, which has watchers $\{C_1, C_2\}$. For $C_1$, assume the blocker is initially $\lnot x_3$; since $\lnot x_3$ is not true, the solver reads the full clause. It finds $x_4$ unassigned, and swaps the watch from $\lnot x_1$ to $x_4$.
Now $C_1$ watches $\lnot x_3$ and $x_4$, so future backtracking and re-assignments to $x_1$ no longer trigger $C_1$.
Propagation using the two-watched literal scheme introduces a chain of dependent memory accesses such as watchlist table $\rightarrow$ watchlist $\rightarrow$ watcher $\rightarrow$ clause.
With off-chip memory, each hop in this chain could stall the solver, forming the core of Challenge~3.

\section{SAT Solving Characterization}
\label{sec:characterization}

\textbf{Characterization Methodology.}
To gather data invisible to CPU profilers, we run a cycle-accurate characterization on a serial CDCL solver modeled after MiniSat~\cite{minisat}, which uses the two-watched literal scheme that is essential for large instances.
Our simulator is deterministic, execution-driven, and cycle-accurate, built in SST~\cite{sst} with caches from SST's memHierarchy and DRAM from Ramulator~2.0~\cite{luo2023ramulator2} (1\,GHz, 128\,KB L1, 16\,MB L2, DDR4-2400); replaying SAT-Accel's recorded search path, it matches SAT-Accel's FPGA solve time to a median 8\% error.

\begin{figure}[t]
  \centering
  \subfloat[L2 Latency (cycles)]{%
    \includegraphics[width=0.48\columnwidth]{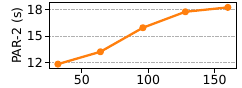}%
    \Description{Line plot of PAR-2 score versus L2 latency, rising steeply.}}%
  \subfloat[L2 Bandwidth (GB/s)]{%
    \includegraphics[width=0.48\columnwidth]{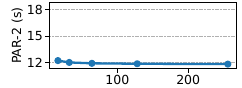}%
    \Description{Line plot of PAR-2 score versus L2 bandwidth, nearly flat.}}\\
  \subfloat[L1 Cache Size (KB)]{%
    \includegraphics[width=0.41\columnwidth]{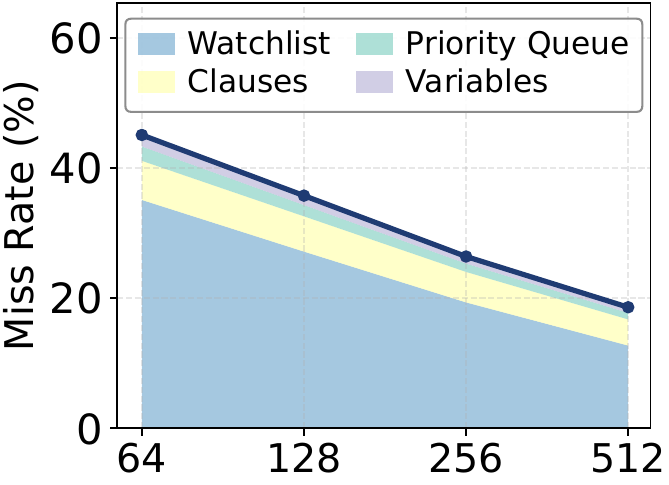}%
    \Description{Line plots of L1 cache miss rates versus cache size for different data structures, showing watchlist with the highest miss rate.}%
    \label{fig:l1_miss_rate}}
  \subfloat[Run Time (\%)]{%
    \includegraphics[width=0.56\columnwidth]{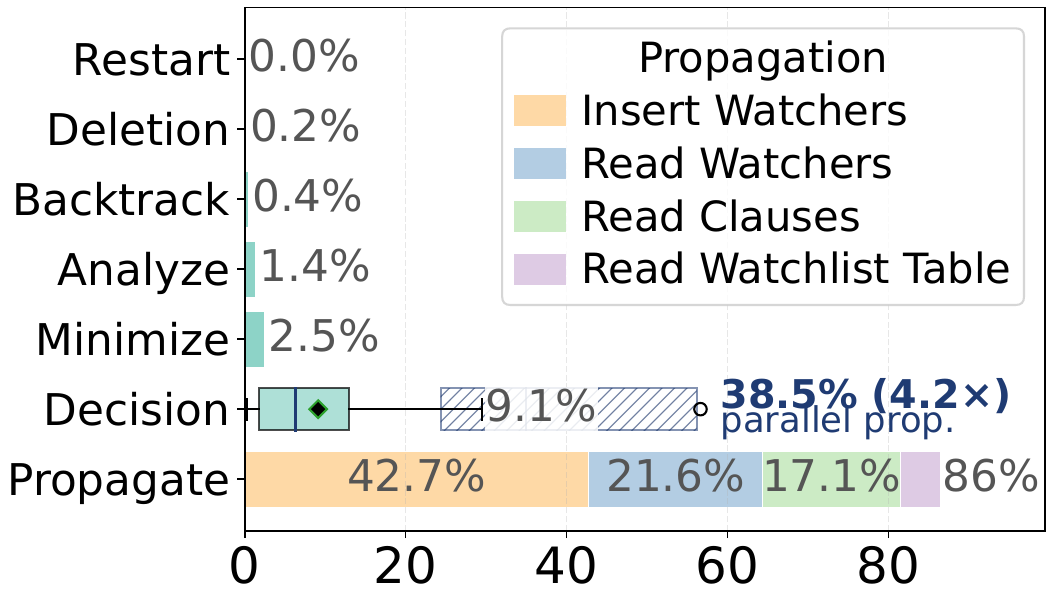}%
    \Description{Stacked bar chart showing run-time breakdown by solver component, with propagation dominating.}%
    \label{fig:runtime_breakdown}}
  \\
  \subfloat[\# Watchers per Literal]{%
    \includegraphics[width=0.48\columnwidth]{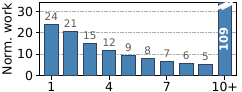}%
    \label{fig:hist_watchers}}%
  \subfloat[\# Literals in Trail]{%
    \includegraphics[width=0.48\columnwidth]{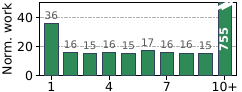}%
    \label{fig:hist_literals}}
  \Description{Two histograms showing distributions of watchers per literal and concurrent literals, both with long tails indicating parallelism opportunities.}
  \caption{Characterization. (a,b)~PAR-2 sensitivity to L2 latency and bandwidth. (c)~L1 miss rate by data structure. (d)~Run-time breakdown by CDCL phase, with propagation detail; the hatched box is decision's share once propagation is parallelized. (e,f)~Histograms of watchers per literal and of literals ready at once; long tails show fine-grained parallelism.\looseness=-1}
  \label{fig:l2_sweep}
\end{figure}

\textbf{Off-Chip Memory Latency Dominance.}
To isolate the memory subsystem, we sweep L2-to-off-chip memory latency and bandwidth independently, reporting \emph{PAR-2} scores (the standard SAT Competition metric that charges $2\times$ timeout for unsolved instances).
Figure~\ref{fig:l2_sweep} reveals high latency sensitivity but diminishing bandwidth returns.
This is expected, as CDCL's pointer-chasing accesses are sequential and stall on each dependent load.
Sattva therefore targets latency hiding by exploiting the ample bandwidth headroom.\looseness=-1

\textbf{Cache Miss Rate Breakdown.}
Figure~\ref{fig:l1_miss_rate} illustrates L1 miss rates across varying L1 cache sizes with off-chip latency and bandwidth held fixed.
That miss rates decrease with larger capacity across all data structures confirms that a standard cache hierarchy captures some locality and serves as the simplest mechanism to hide off-chip latency.\looseness=-1

\textbf{Run-Time Breakdown.}
Figure~\ref{fig:runtime_breakdown} decomposes execution time.
\emph{Propagation} dominates, followed by \emph{decision}. 
Within propagation, watchlist operations account for over 80\% of cycles, so efficient watcher insertion and deletion are critical.
Once propagation is parallelized, decision grows 4.2$\times$, to 39\% of run time.
This motivates a pipelined, scalable priority queue to speed up decision.

\textbf{Propagation Parallelism Potential.}
Traditionally, propagation is viewed as inherently sequential, yet our analysis reveals substantial untapped parallelism at two granularities.
The histograms in Figures~\ref{fig:hist_watchers} and~\ref{fig:hist_literals} (with counts normalized by bin index since larger bins carry more work) show that a literal often has many watchers (clauses) to check at once and that the trail often holds many literals ready to propagate simultaneously.
This fine-grained parallelism is riddled with races, so it is costly for CPUs and impractical in software; it demands dedicated race-prevention hardware, a core contribution of Sattva detailed in Section~\ref{sec:para_prop}.

\textbf{Design Principles.}
These results establish four principles that shape Sattva.
SAT is \textbf{latency-centric:} latency dominates while bandwidth is underutilized, so we prefetch and overlap requests to hide off-chip latency within the bandwidth headroom.
\textbf{Caches} capture part of the locality, but propagation reads several structures at once, so each structure gets its own cache and ports.
We focus on \textbf{hotspots:} the watchlist data structure and the propagation and decision phases.
Lastly, we target the \textbf{untapped parallelism} in propagation at both the clause and variable levels, the latter left unexploited by prior accelerators.

\section{Sattva Architecture Overview}
\label{sec:overview}

\begin{figure}[t]
  \centering
  \includegraphics[width=\columnwidth]{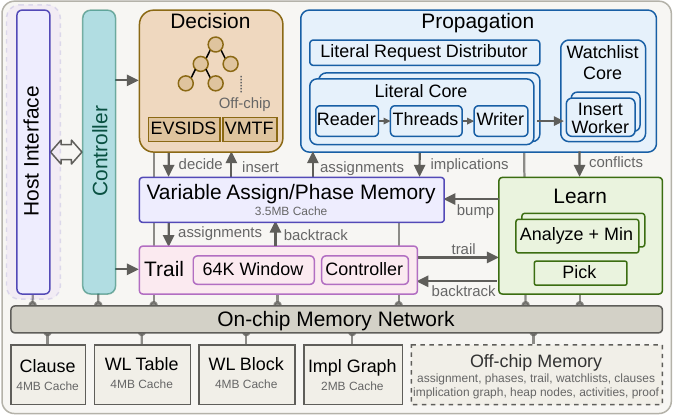}
  \Description{Block diagram of Sattva system showing the accelerated CDCL core and the memory hierarchy.}
  \caption{Sattva system organization.}
  \label{fig:system_overview}
\end{figure}

\textbf{Parallelism Strategy.}
Recall the CDCL loop in Figure~\ref{fig:cdcl_flow}.
Sattva parallelizes propagation at the variable and clause levels, pipelines the decision priority queue, and learns from several conflicts at once.
Dedicated hardware resolves propagation's data hazards, and atomic operations in the assignment memory resolve decision's.
The phases also overlap.
Backtracking starts while the learned clause is being minimized, and bumps overlap the next propagation.\looseness=-1

\textbf{Modules.}
Figure~\ref{fig:system_overview} shows Sattva's organization.
A controller runs the CDCL control flow, including restarts, mode switches, and clause deletion.
\emph{Propagation} scans watchlists with 8 literal cores of 32 threads each (Section~\ref{sec:para_prop}).
The \emph{variable assignment memory} holds every variable's value and orders all assignments, and the \emph{trail block} records them and feeds them back to propagation (Section~\ref{sec:para_prop}).
The \emph{learn engine} analyzes up to four conflicts in parallel lanes and minimizes the chosen clauses (Section~\ref{sec:multi_learn}).
\emph{Decision} is a pipelined priority queue supporting two heuristics (Section~\ref{sec:pq}).
Large structures live off chip behind per-structure caches (Section~\ref{sec:offchip}).\looseness=-1

\textbf{A Round in Hardware.}
We follow one round of the loop in Figure~\ref{fig:cdcl_flow} through the modules.
In \emph{decision}, the priority queue pops a variable and claims it in the assignment memory, which assigns it and appends it to the trail.
In \emph{propagation}, the trail dispatches each new literal to a literal core.
A clause that becomes unit sends its literal back to the assignment memory, so implications reach the trail by the same path as decisions.
A \emph{conflict} is reported in the core's response, and the round ends after four conflicts or once the trail is fully propagated.
In \emph{learning}, each learn lane analyzes one conflict as in Section~\ref{sec:background}.
The trail block streams the trail to the lanes newest first, and a lane reads the reason clause of each literal it resolves through the implication graph.
The controller receives the chosen clause and its backtrack level.
In \emph{backtracking}, the trail block unwinds to that level, and each unassigned variable returns to the priority queue.
The controller then asserts the learned clause's literal, which starts the next round.
Between rounds, the controller also runs restarts and clause deletion.

\textbf{Host Interface and Programmability.}
Similar to an FPGA or GPU card, Sattva is a PCIe accelerator card with its own off-chip memory.
The host parses and preprocesses the formula and loads it into the card's memory, and the accelerator then solves it on its own.
It returns a satisfying assignment or a DRAT proof of unsatisfiability~\cite{wetzler2014drattrim}.
The preprocessed formula is again in DIMACS CNF, so the host can run any existing preprocessor, and Sattva uses Kissat's.
The host selects the search heuristics at run time (Table~\ref{tab:config}).
Their policies run in the controller, built with high-level synthesis for easy changes, and use small datapath hooks such as a second activity table, extra phase bits, and exact LBD.

\begin{table}[t]
\centering
\caption{Data placement.}
\label{tab:mem_partition}
\footnotesize
\setlength{\tabcolsep}{2pt}
\renewcommand{\arraystretch}{1.05}
\begin{tabular*}{\columnwidth}{@{\extracolsep{\fill}}llll@{}}
\toprule
\textbf{Structure} & \textbf{Entry} & \textbf{On chip} & \textbf{Off chip}\\
\midrule
Assign./phases   & 6 bits/var.        & 1.5 + 2\,MB caches       & all assignments\\
Trail            & 28 bits/lit.       & 64K-entry window         & older entries\\
Watchlist table  & 64\,B/lit.         & 4\,MB cache              & all entries\\
Watchlist blocks & 8\,B/watcher       & 4\,MB cache              & all blocks\\
Clauses          & 32\,B lines        & 4\,MB cache              & all clauses\\
Implication graph& 8\,B/var.          & 2\,MB cache              & all levels, reasons\\
Priority queue   & 8\,B/node          & levels 0--13, 1.5\,MB caches & deeper levels, activities\\
Learn marks      & 2 bits/var.        & 1\,MB tables             & overflow\\
\bottomrule
\end{tabular*}
\vspace{-2pt}%
\end{table}

\textbf{Data Placement.}
Table~\ref{tab:mem_partition} lists where each structure lives.
Every structure that grows with the formula lives in off-chip memory, behind its own cache or an on-chip window.
Nothing on chip grows with the formula.
On our FPGA card's 16\,GB of HBM (Section~\ref{sec:eval_fpga}), Sattva admits up to 62.9M variables and 4\,GB of clauses.

\section{Dual-Level Parallel Propagation}
\label{sec:parallel_prop}

\label{sec:para_prop}
\textbf{Algorithmic Principle.}
Recall how propagation processes trail literals one at a time: for each literal, the solver visits every clause watching its negation.
Crucially, checks on different clauses within one literal's watchlist are independent reads, and  processing different literals from the trail touches disjoint watchlists.
There is therefore no inherent algorithmic barrier to processing \emph{multiple clauses per literal} and \emph{multiple literals} concurrently.
Our characterization confirms substantial potential for parallelism at both levels.
The challenge is purely a systems one: concurrent execution introduces data hazards on shared structures that require dedicated synchronization hardware.

\begin{figure}[t]%
  \centering
  \includegraphics[width=\columnwidth]{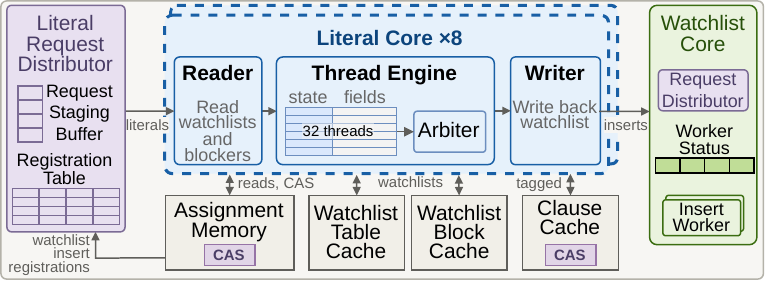}
  \Description{Block diagram of the propagation engine showing literal and watcher distributors, workers, and synchronization modules highlighted in purple.}
  \caption{Propagation engine with synchronization modules.}
  \label{fig:prop_engine}
\end{figure}

\textbf{Level 1: Literal Cores.}
Figure~\ref{fig:prop_engine} shows the propagation engine.
The \emph{Literal Request Distributor} sends each assigned literal to one of 8 \emph{literal cores}, which gives variable-level parallelism.
In each core, a \emph{reader} walks the literal's watchlist, \emph{threads} check its clauses, and a \emph{writer} updates the watchlist.
The reader first checks each watcher's blocker in the assignment memory, and a true blocker means the clause is satisfied.
Most watchers take no thread and no clause read.
A binary clause needs no thread either, as its blocker is its other literal and one compare-and-set (CAS) on it decides the clause.

\suppressfloats[t]%
\begin{figure}[t]
  \centering
  \includegraphics[scale=0.80]{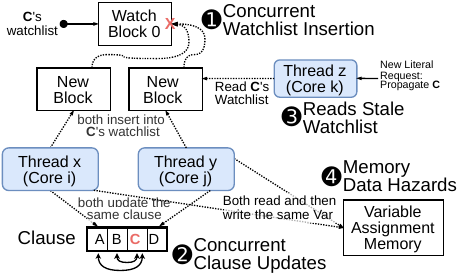}
  \Description{Diagrams illustrating four race conditions in parallel propagation with concurrent watchlist, clause, stale data, and variable assignment hazards.}
  \caption{Four races in parallel propagation: \ding{202}~concurrent insertions into one watchlist; \ding{203}~two threads moving watches in the same clause; \ding{204}~a core scans a watchlist before an insertion lands; \ding{205}~RAW/WAW hazards on a variable's assignment.}
  \label{fig:race_conditions}
\end{figure}

\textbf{Level 2: Threads.}
Each core checks up to 32 of its literal's clauses at once, one per thread, which gives clause-level parallelism.
A thread reads its clause and checks the other watched literal, $p$.
(1)~If $p$ is true, the clause is satisfied.
(2)~If not, the thread scans for a literal that is not false and moves the watch to it.
(3)~If none is found and $p$ is unassigned, the clause is unit, and the thread assigns $p$.
(4)~If $p$ is false, the clause is a conflict.
A thread's state is the answer it waits for.
When that answer arrives, the thread takes its next step and issues its next request in the same cycle, so switching threads costs nothing.
Every request carries a tag, so answers can return in any order.
A core thus keeps many clause reads in flight, using the bandwidth headroom of Section~\ref{sec:characterization}.

\textbf{Decoupled Watchlists and Clauses.}
The reader walks the watchlist ahead of the threads and prefetches its blocks (Section~\ref{sec:prefetch}), so it keeps feeding threads while they wait on clauses.
Threads only report verdicts and never update a watchlist themselves.
The writer updates the scanned list, and a separate \emph{watchlist core} inserts moved watches into their new lists, so no thread waits on a watchlist update.
Each watcher saves the clause line where its last scan stopped, so a thread resumes there and skips literals already found false.

\textbf{Assignments and the Trail.}
Every assignment, from an implication or a decision, goes through the \emph{variable assignment memory} (Section~\ref{sec:va}), which serves all requests in a single order.
The race fixes and the correctness argument below rely on this order.
An implication assigns its variable with a CAS, which writes only if the variable is unassigned, and a decision \emph{claims} its variable the same way (Section~\ref{sec:pq}).
The trail lists assignments in the memory's order, so it stays in implication order even though the cores finish out of order.
It also serves as the propagation queue and hands each new assignment to a literal core.

\textbf{Races and Their Prevention.}
Concurrent execution introduces four race conditions on shared data structures (Figure~\ref{fig:race_conditions}), and Figure~\ref{fig:prop_engine} highlights (in purple) the synchronization that resolves each.
In race~\ding{202}, concurrent insertions into one watchlist can corrupt its links, so the watchlist core sends every insertion into one watchlist to the same insert worker.
In race~\ding{203}, two threads move watches in the same clause.
The clause cache supports CAS on a clause word, so moving a watch needs no lock: when two threads pick the same literal, only one CAS succeeds, and the other thread picks another literal.
In race~\ding{204}, a core scans a watchlist before a moved watch lands in it and misses that clause.
So when a thread's read finds its new watched literal not false, the same read also \emph{registers} the coming insertion.
The assignment memory's order then decides the outcome.
If the literal becomes false later, its scan waits until the insertion lands.
If it became false earlier, the read sees it false, and the thread picks another literal.
Race~\ding{205}, RAW and WAW hazards on a variable's assignment, is resolved by the assignment memory's CAS, and decisions claim variables atomically.

\suppressfloats[t]%
\begin{figure}[t]
  \centering
  \includegraphics[scale=0.75]{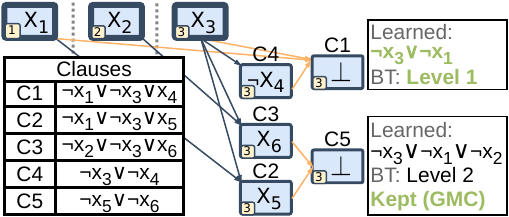}
  \Description{Implication graph example showing two simultaneous conflicts producing different 1-UIP learned clauses with different backtrack levels.}
  \caption{Multi-learn example with implication graph (bold boxes are decisions). Parallel propagation finds two conflicts, analyzed in parallel. $C_1$'s clause backtracks further and asserts. As the levels differ, $C_5$'s clause is also kept.}
  \label{fig:multi_learn}
\end{figure}

\textbf{Correctness.}
These mechanisms keep the guarantees of sequential propagation under any interleaving.
A CAS assigns each variable at most once, and a thread whose CAS finds the opposite value reports a conflict, so no implication is lost.
Since the trail is in implication order, each reason clause's other literals are false earlier on the trail, as learning requires.
The fixes for races~\ding{202}--\ding{204} never drop a watch or hide an insertion from a scan, so a clause is checked whenever one of its watched literals becomes false.
A round without conflicts therefore leaves no clause unit or false, as in a sequential solver.
A round ends only when no literal is in flight and every assignment is recorded, and the backtrack finishes before any thread reads again.
Clause deletion runs between rounds, never deletes a reason, and frees a clause only after both its watchers are dropped.\looseness=-1

\section{Multi-Conflict Learning}
\label{sec:multi_learn}

Traditional CDCL solvers analyze and backtrack from the first conflict they encounter.
However, by instead finishing propagation on all remaining trail literals, the solver can uncover additional conflicts.
These additional conflicts can produce learned clauses with lower backtrack levels, which can prune more search space.
Software solvers have tried this idea: one keeps the shortest of the clauses~\cite{zchaff2004}, and another the one with the lowest LBD~\cite{oliveras2023multiconflict}.
Both report little effect on run time.
Sattva's policy backtracks to the lowest level among the clauses, as~\cite{yasmin2020} does, and keeps a second clause under a gate.
Its architecture makes the extra conflicts cheap: parallel propagation finds them faster, and parallel lanes analyze them at the same time.

Figure~\ref{fig:multi_learn} revisits the example of Figure~\ref{fig:cdcl_example}.
After the same three decisions, suppose $C_5$ ($\lnot x_5 \lor \lnot x_6$) conflicts first.
Resolving $x_6$ and $x_5$ with their reasons $C_3$ and $C_2$ leaves $x_3$ as the 1-UIP and yields ($\lnot x_3 \lor \lnot x_1 \lor \lnot x_2$), with backtrack level~2.
Continuing propagation also finds the conflict on $C_1$, whose clause ($\lnot x_1 \lor \lnot x_3$) is shorter and backtracks to level~1.

\textbf{Multi-Learn Protocol.}
We change when propagation stops, from the first conflict to either the end of the trail or a cap of $K$ conflicts ($K{=}4$).
Each conflict goes to one of $K$ learn lanes, which derive 1-UIP clauses in parallel.
The lanes only read the shared trail and implication graph, and each keeps its marks in its own hashed table that spills off chip, so the lanes never race.
Once analysis finishes, we pick the clause with the \emph{minimum} backtrack level, breaking ties by size.
When the lanes disagree on the backtrack level, we also keep one more clause, a scheme we call \emph{gated multi-commit (GMC)}.
It is the clause with the lowest estimated LBD, and its lane minimizes it while the winner is minimized.
Lanes left without a clause help minimize the chosen ones.
After minimization, the clause with the lower backtrack level asserts, and the other is added with its watches and takes effect in a later round.

\textbf{Trade-Offs.}
Analyzing more conflicts lengthens each round, so we cap $K$.
Committing a second clause recovers work the lanes already did, but it grows the database and adds propagation, so we commit one clause under a gate rather than every non-winner.
On CPU threads, the longer rounds outweigh the shorter search, while Sattva's lanes analyze the conflicts at the same time (Section~\ref{sec:eval_ml}).

\section{Scalable Memory System}
\label{sec:offchip}

Every structure that grows with the formula lives in off-chip memory (Table~\ref{tab:mem_partition}).
CDCL's irregular, data-dependent accesses and skewed structure sizes favor caches over scratchpads, which would need explicit management that reinvents a cache.
Sattva gives each structure its own cache and tailors the caches, the layouts, and the prefetchers to CDCL.

\textbf{Per-Structure Caches.}
We choose per-structure caches because they are more efficient to implement and a shared cache of equal size shows no clear hit-rate advantage.
In our system, four banked, 4-way write-back caches serve the clauses (4\,MB), watchlist table (4\,MB), watchlist blocks (4\,MB), and implication graph (2\,MB).
A port reaches only its own structure's banks, so the crossbars stay small, and a burst of requests to one structure never queues another's. 
Smaller caches are also easier to place next to their clients and to close timing on.
With one cache per structure, no coherence protocol is needed.
Each cache is built for its clients' parallelism.
Every client has its own port, so the 256 threads chase pointers at once.
Each bank tracks 16 misses, a request to a line already being fetched joins that miss, and answers return out of order by request ID, so misses overlap and a hit never waits behind one.
The clause and watchlist caches interleave their lines across HBM pseudo-channels, so overlapped misses use the bandwidth headroom of Section~\ref{sec:characterization}.
Once a write is acknowledged, every later read from any port sees it.
The clause cache also supports CAS on a 32-bit word, which makes watch moves lock-free (Section~\ref{sec:para_prop}) and clause deletion lazy.\looseness=-1

\textbf{Assignment Memory.}
\label{sec:va}
The assignment memory holds each variable's value, saved phases, and in-heap bit (Section~\ref{sec:pq}).
It is a cache of 2M variables with a 2\,MB second level, backed by off-chip memory, so it does not bound the formula size.
Variables interleave across 8 banks with two ports each, so it serves up to 16 requests per cycle, and more literal cores need only more banks.
The banks serve requests in a fixed order each cycle, and a miss holds back later requests to its line, so the memory keeps the single order of Section~\ref{sec:para_prop}.
Backtracking \emph{unassigns} variables and saves each value as its phase on the way.

\textbf{Trail.}
The trail is only appended, walked, and unwound in order, so it needs no cache.
A 64K-entry on-chip window holds its top, and older entries stream to and from off-chip memory in bursts, so the trail has no length or level limit.
Between rounds, the trail block unwinds one assignment per cycle, streams the trail to the learn lanes, and finds each level's decision, which lets a restart keep part of the trail (\emph{trail reuse}).

\begin{figure}[t]
  \centering
  \includegraphics[width=0.8\columnwidth]{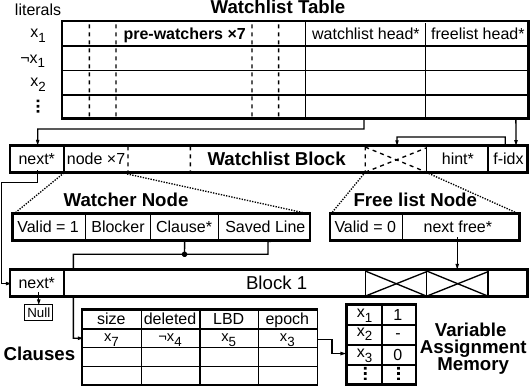}
  \Description{Diagram of the watchlist data structure: a watchlist table with pre-watchers and list heads, blocked linked lists with next and hint pointers, watcher and free-list nodes, a clause with its header, and the variable assignment memory.}
  \caption{Watchlist layout: a table entry per literal with pre-watchers and list heads, blocked lists with next and hint pointers, and a singly linked free list. A watcher stores its blocker, clause pointer, and saved line.}
  \label{fig:watchlist_layout}
\end{figure}

\textbf{Watchlists.}
\label{sec:watchlists}
Figure~\ref{fig:watchlist_layout} shows how Sattva stores the two-watched literal scheme (Section~\ref{sec:background}).
Watchlists vary widely in length and change constantly during propagation, so we store them as blocked linked lists.
Each literal has a 64\,B entry in the watchlist table that holds the list head, the free-list head, and seven \emph{pre-watchers}, watchers kept in the entry itself.
Most watchlists are short (Figure~\ref{fig:hist_watchers}), so a scan usually reads no block.
Each 64\,B watchlist block holds seven watchers, the next-block pointer, and a hint to the block after next (Section~\ref{sec:prefetch}).
A watcher holds the clause pointer, the blocker, and the clause line where its last scan stopped, so the next scan resumes there.
Moving watches leaves free slots scattered across a list.
A free list links them in chain order, so an insertion takes a free pre-watcher, the first free slot, or a new block, in constant time.
The core that scans a list rebuilds its free list as it goes, and emptied blocks return to an allocator that spills off chip.

\textbf{Clauses and Lazy Deletion.}
\label{sec:clauses}
Clauses are stored in 32\,B cache lines, so one read returns the header and the first six or seven literals.
A segregated free-list allocator with boundary tags manages the learned clauses, and an off-chip array lists them for deletion.
Deletion never walks a watchlist.
Deleting a clause is a single header write that sets a deleted tag and a count of two watchers.
When propagation next reaches one of its watchers, it sees the tag, drops the watcher without reading the rest of the clause, and decrements the count with a CAS.
The second drop frees the clause through the allocator, which runs alongside the controller.
Choosing what to delete needs no sort either.
Clauses are ranked by a histogram of LBD and size, and a clause's age is the number of deletion passes since it was learned or last used, from an epoch stored in its header.

\textbf{Prefetching.}
\label{sec:prefetch}
CDCL's pointer chain is partly predictable, so three prefetchers run ahead of it.
They issue \emph{touches}, cache reads that return no data and are dropped when MSHRs run low, so a prefetch never delays a demand access.
(1)~An assignment waiting in the trail touches its watchlist-table entry before its literal is dispatched.
(2)~As a watchlist block arrives, the reader touches the block after next through the block's hint, which the writer keeps up to date.
(3)~The learn engine touches the reason clauses of the trail entries it will analyze next.

\section{SAT-Tailored Priority Queue}
\label{sec:pq}

\begin{figure}[t]
  \centering
  \includegraphics[width=\columnwidth]{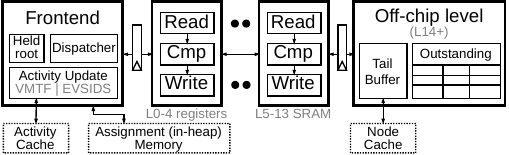}
  \Description{Diagram of pipelined priority queue showing register levels, on-chip SRAM levels with per-level controllers, and off-chip levels with centralized controller.}
  \caption{Pipelined priority queue with per-level controllers. Lower levels reside on chip; higher levels live off chip under a centralized controller with out-of-order servicing.}
  \label{fig:pqueue}
\end{figure}

A decision picks the most active unassigned variable.
MiniSat's exponential variable state independent decaying sum (EVSIDS), for example, bumps the activity of the variables in each conflict and decays all activities, so variables from recent conflicts rank highest~\cite{biere2015scoring}.
Solvers thus keep the variables sorted by activity, and a priority queue is the natural choice.
In CDCL, the queue serves three operations.
A decision pops its top, a bump raises a variable's activity, and backtracking reinserts the variables it unassigns.

\textbf{Pipelined Heap.}
Once propagation is parallel, decision becomes the next bottleneck (Section~\ref{sec:characterization}), so the heap must be fast.
Like prior pipelined heaps~\cite{pipelinedheap01}, Sattva gives each level its own controller, so a new operation can enter at the root while earlier ones move down the tree (Figure~\ref{fig:pqueue}).
Insertions propagate top-down, and deletions replace the root with the last node and bubble down.
The heap sustains one insert per cycle and one delete every two cycles.\looseness=-1

\textbf{Scaling Off Chip.}
However, industrial formulas have millions of variables, and prior hardware queues keep every node on chip.
Sattva keeps only levels 0--13 on chip, where the pipelined levels absorb most of the work, and moves the deeper levels off chip under a new off-chip level controller that hides their latency.
Its \emph{tail buffer} keeps the last nodes on chip, so a delete finds its replacement and an insert makes its final write without going off chip.
The controller also issues multi-level memory requests through a 1\,MB node cache.
An insertion knows its path in advance and reads all its off-chip levels at once, and a deletion fetches two levels per round trip.

\textbf{SAT-Specific Bump Operation.}
Pipelined heaps start every operation at the root, but a bump must change the priority of a node anywhere in the tree.
Our \textbf{key insight} is that a bump never needs to move the node, because a fresh copy at the new activity serves just as well.
Sattva therefore does not track each variable's position in the heap.
A bump only updates the variable's activity, which leaves its copy in the tree \emph{stale}.
If the variable is assigned, it cannot be decided until backtracking unassigns it, so backtracking inserts the fresh copy then.
If it is unassigned, the bump inserts the fresh copy at once.
Either way, the variable returns to the heap at its new activity, whichever of the two reaches it first, so bumps can run concurrently with backtracking.

\textbf{Tracking Stale Copies.}
Each variable has an \emph{in-heap} bit beside its value in the assignment memory, set while the heap holds a live copy of it.
Backtracking sets the bit as it unassigns the variable, and a bump of an assigned variable clears it.
A decision pops the root and \emph{claims} its variable in one atomic operation, which assigns it only if it is unassigned and still has its in-heap bit set.
A stale root fails its claim, and the heap pops again, so stale copies can change only the order of decisions, never their correctness.
When the heap is idle, it pops the next root early and holds it, so a decision needs only the claim.
Stale copies waste pops, so when they outnumber the live copies, the heap \emph{rebuilds} by emptying the tree and reinserting every variable whose in-heap bit is set.

\textbf{Two Heuristics, One Heap.}
Kissat~\cite{kissat24} periodically switches between EVSIDS and a second heuristic, variable move-to-front (VMTF)~\cite{biere2015scoring}.
VMTF moves each bumped variable to the front of a queue and decides the first unassigned one.
Software keeps VMTF in a linked list, but it can reuse the pipelined heap, which saves hardware.
VMTF uses a timestamp as the heap key.
A bump writes the next stamp, so the most recently bumped variable sits at the root, as at the front of VMTF's queue.
Sattva keeps an activity table for each heuristic off chip, behind a 512\,KB activity cache, and orders the heap by the current one's table.
A switch is then a rebuild from the other table, and rescaling EVSIDS keys also rides on a rebuild.

\section{FPGA Evaluation}
\label{sec:eval_fpga}

We evaluate Sattva in two parts: as measured on the FPGA at 206\,MHz against prior FPGA accelerators (this section), and projected to 3\,GHz against CPU solvers on SAT Competition 2026 instances (Section~\ref{sec:eval_3g}).

\begin{table}[t]
\centering
\caption{Sattva's run-time settings.}
\label{tab:config}
\footnotesize
\setlength{\tabcolsep}{1.5pt}
\renewcommand{\arraystretch}{1.08}
\begin{tabularx}{\columnwidth}{|>{\bfseries}l|>{\raggedright\arraybackslash}X|}
\hline
\multicolumn{2}{|c|}{\textbf{Run-time heuristic presets}: Kissat [MiniSat]}\\\hline
Decide & mode switching: VMTF (focused) / EVSIDS (stable) [EVSIDS]\\\hline
Phases & target phases, best/original/inverted rephasing [phase saving]\\\hline
Restarts & focused/stable modes: LBD EMA + reluctant doubling [Luby]\\\hline
Reduce & LBD tiers (fixed or adapted to clause usage); tunable interval and fraction\\\hline
\end{tabularx}\par\nointerlineskip
\begin{tabularx}{\columnwidth}{|>{\bfseries}l|>{\centering\arraybackslash}X|>{\bfseries}l|>{\centering\arraybackslash}X|>{\bfseries}l|>{\centering\arraybackslash}X|}
\multicolumn{6}{|c|}{\textbf{Hardware run-time settings} (default in bold)}\\\hline
Cores & 1--\textbf{8} & Thr./core & 8--\textbf{32} & Multi-conf.\ $K$ & 1--\textbf{4}\\\hline
GMC & \textbf{on}/off & Heap & \textbf{pipel.}/serial & Prefetch & \textbf{on}/off\\\hline
Lucky passes & \textbf{on}/off & Trail reuse & \textbf{on}/off & Preprocess & \textbf{on}/off\\\hline
\multicolumn{6}{|c|}{\textbf{HBM throttle} (any target clock): \textbf{100\,ns} latency, \textbf{14.4\,GB/s} per pseudo-channel}\\\hline
\end{tabularx}
\end{table}

\begin{table}[t]
\centering
\caption{Software and hardware SAT solvers compared.\looseness=-1}
\label{tab:solvers}
\footnotesize
\setlength{\tabcolsep}{1.6pt}
\renewcommand{\arraystretch}{1.05}
\begin{tabular*}{\columnwidth}{@{\extracolsep{\fill}}|l|l|r|r|r|l|}
\hline
\textbf{System} & \textbf{Platform} & \textbf{Freq} & \textbf{On-chip} & \textbf{Max var/cl.} & \textbf{Heuristics}\\\hline
\multicolumn{6}{|l|}{\textit{FPGA evaluation (Section~\ref{sec:eval_fpga})}}\\\hline
SATHard~\cite{sathard19}   & ZedBoard & unknown  & 0.48\,MB & 16K / 16K  & MiniSat-like\\\hline
VeriSAT~\cite{verisat}     & ZU9EG    & 150\,MHz & 3\,MB    & 16K / 1M   & MiniSat-like\\\hline
SAT-Accel~\cite{sataccel}  & U55C     & 230\,MHz & 29\,MB   & 32K / 131K & MiniSat\\\hline
\textbf{Sattva}  & U55C        & 206\,MHz & 20.3\,MB & --$^a$ & MiniSat preset\\\hline
\multicolumn{6}{|l|}{\textit{3\,GHz evaluation (Section~\ref{sec:eval_3g})}}\\\hline
MiniSat 2.2   & EPYC, 1 thr.  & 3.5\,GHz & 96\,MB$^b$ & -- & MiniSat\\\hline
Kissat 4.0.4  & EPYC, 1 thr.  & 3.5\,GHz & 96\,MB$^b$ & -- & full Kissat\\\hline
MT$^c$        & EPYC, 16 thr. & 3.5\,GHz & 96\,MB$^b$ & -- & MiniSat, Kissat\\\hline
\textbf{Sattva}  & 8\,nm       & 3\,GHz   & 20.3\,MB & --$^a$ & Kissat preset\\\hline
\end{tabular*}\\[1pt]
{\footnotesize\raggedright $^a$Bounded only by the 16\,GB of HBM. $^b$AMD EPYC 7773X; the L3 of one 8-core chiplet. $^c$MiniSat and Kissat on 16 threads of one chiplet,
parallelized as Sattva is.\par}
\end{table}

\begin{table}[t]
\centering
\caption{Benchmark scale; maxima in parentheses, and an unsolved instance counts as 1\,h.}
\label{tab:bench}
\footnotesize
\setlength{\tabcolsep}{1.6pt}
\renewcommand{\arraystretch}{1.05}
\begin{tabular*}{\columnwidth}{@{\extracolsep{\fill}}|l|r|r|r|l|}
\hline
\textbf{Benchmark} & \textbf{Inst.} & \textbf{Avg. variables} & \textbf{Avg. clauses} & \textbf{Avg. CPU time}\\\hline
SATLIB (VeriSAT's)  & 5,667 & 79 (4.7K)    & 591 (149K)   & MiniSat: 2.6\,ms (2.0\,s)\\\hline
SAT-Accel's         & 46    & 2.6K (17K)   & 25.2K (88K)  & Kissat: 0.08\,s (1.4\,s)\\\hline
\textbf{SC26-100}   & 100   & \textbf{117K (3.6M)} & \textbf{1.4M (35.6M)} & \textbf{Kissat: 1873\,s ($>$1\,h)}\\\hline
\end{tabular*}
\end{table}

\begin{figure*}[t]
  \centering
  \begin{minipage}[t]{\columnwidth}
    \centering
    \includegraphics[width=\columnwidth]{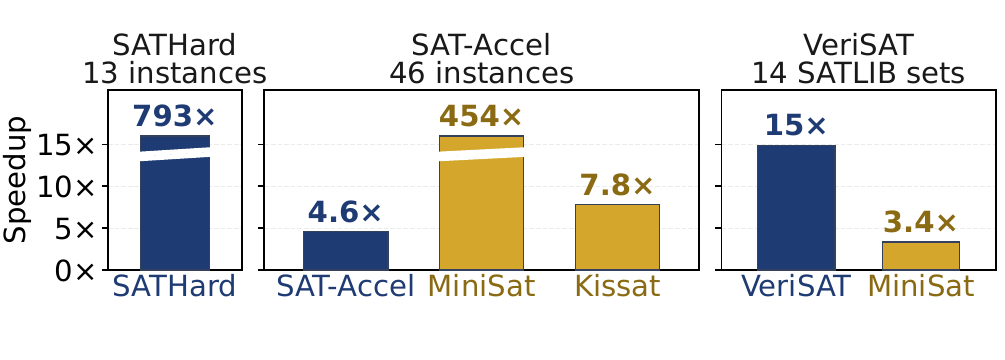}
    \Description{Bar chart, one panel per prior FPGA accelerator's benchmark set, giving Sattva's mean speedup over that accelerator and over the CPU solvers its paper timed.}
    \caption{On the FPGA at 206\,MHz, Sattva beats every prior accelerator, and the CPU solvers its paper timed, on that accelerator's own benchmarks. Bars show the mean speedup, and bars past the axis are cut.}
    \label{fig:eval_accel}
  \end{minipage}\hfill
  \begin{minipage}[t]{\columnwidth}
    \centering
    \includegraphics[width=\columnwidth]{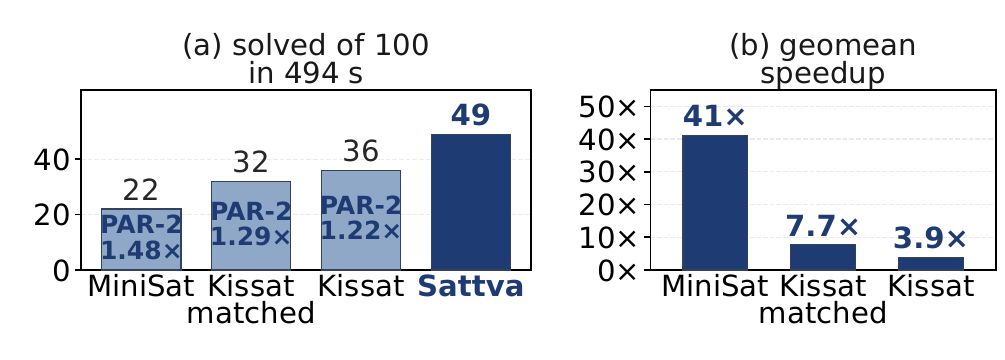}
    \Description{Two bar charts on SC26-100: instances solved by MiniSat, Kissat matched, Kissat, and Sattva within 494 seconds, and Sattva's geomean speedup over each CPU solver on every instance either solves.}
    \caption{At 3\,GHz, Sattva solves more SC26-100 instances than every CPU solver and is faster on the instances either solves. (a)~Instances solved in 494\,s. (b)~Geomean speedup on every instance either solves.}
    \label{fig:eval_cpu}
  \end{minipage}
  \par\vspace{4pt}
  \includegraphics[width=\textwidth]{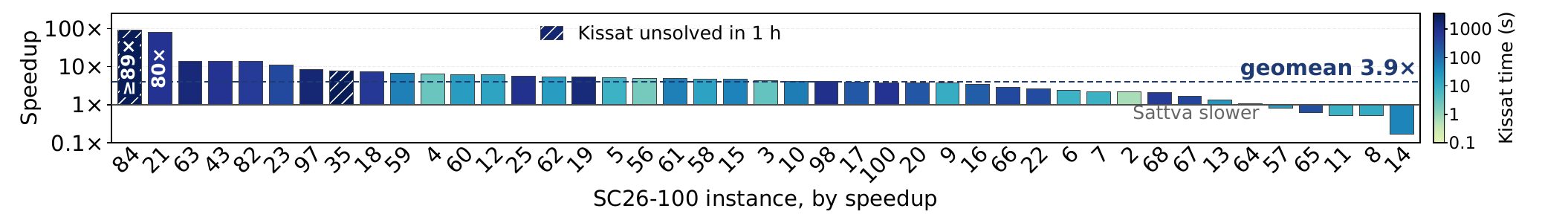}
  \Description{Bar chart of Sattva's speedup over Kissat on each SC26-100 instance either solves, sorted from largest to smallest on a log scale, with bars colored by Kissat's time and a dashed line at the 3.9 times geomean.}
  \caption{Sattva's speedup over Kissat on every SC26-100 instance either solver finishes, sorted. Six instances solved before search are left out. Each bar is colored by Kissat's time, so the largest speedups come on the hardest instances.}
  \label{fig:eval_perinst}
\end{figure*}

\begin{figure*}[t]
  \begin{minipage}[t]{0.32\textwidth}
    \centering
    \includegraphics[width=\linewidth]{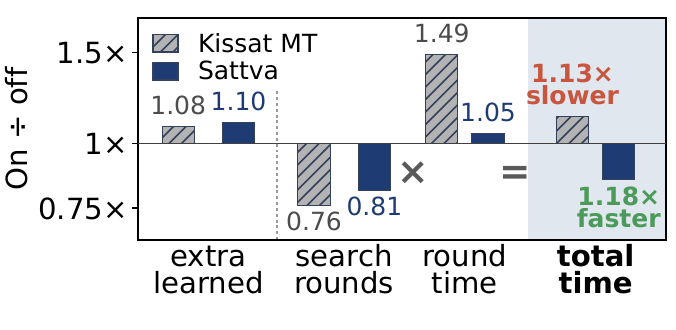}
    \Description{Bars of multi-learn on over off, in Kissat MT and in Sattva, for clauses learned per conflict round, then search rounds times round time equals total time; Kissat MT ends 1.13 times slower and Sattva 1.18 times faster.}
    \caption{Multi-learn shortens the search in both Kissat MT and Sattva, but only Sattva keeps each round cheap and gets faster. Bars show each measure with multi-learn over without (geomean).}
    \label{fig:eval_ml}
  \end{minipage}\hfill
  \begin{minipage}[t]{0.32\textwidth}
    \centering
    \includegraphics[width=\linewidth]{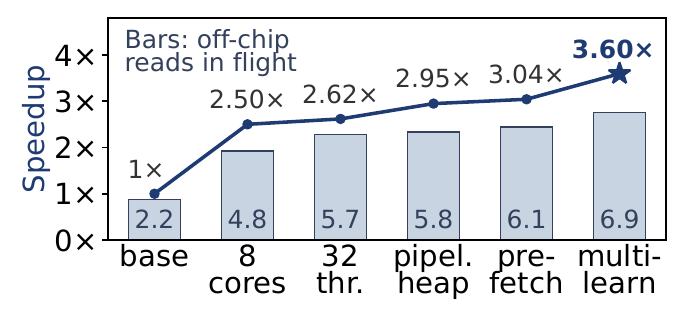}
    \Description{Line chart of geomean speedup in cycles over the base as each hardware mechanism is turned on in order, rising from 1 to 3.60, over bars of the mean number of off-chip reads in flight, rising from 2.2 to 6.9.}
    \caption{Every mechanism adds to the speedup (line, geomean) and to the off-chip reads in flight (bars, mean), each turned on in order at run time on the same hardware.}
    \label{fig:eval_ablation}
  \end{minipage}\hfill
  \begin{minipage}[t]{0.32\textwidth}
    \centering
    \includegraphics[width=\linewidth]{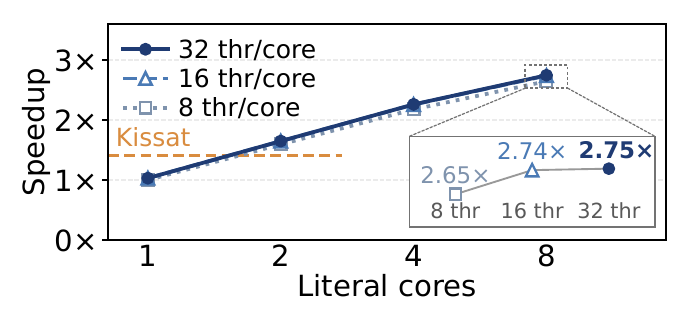}
    \Description{Line chart of the lucky passes' geomean speedup over one core with eight threads, rising with the number of literal cores; one line per threads per core. An inset magnifies the eight-core point: 2.65x, 2.74x and 2.75x for 8, 16 and 32 threads per core.}
    \caption{Propagation scales with literal cores, while more threads per core add a few percent (geomean speedup of the lucky passes over one core). The dashed line is Kissat's lucky passes on the CPU.}
    \label{fig:eval_prop}
  \end{minipage}
  \par\vspace{5pt}
  \begin{minipage}[t]{0.43\textwidth}
    \centering
    \includegraphics[width=\linewidth]{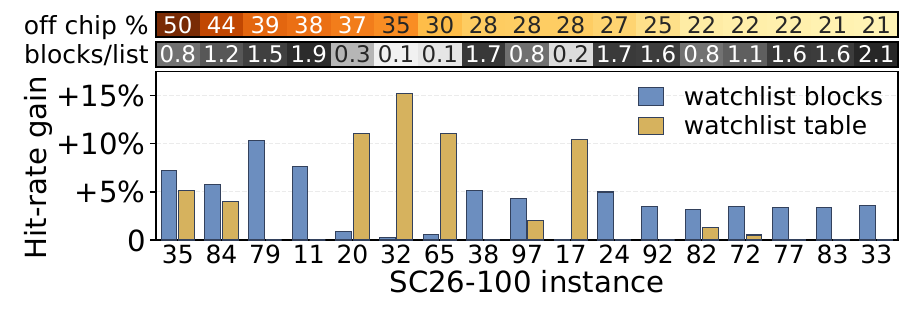}
    \caption{Prefetching adds cache hits on instances that need off-chip memory.}
    \label{fig:eval_cache}
  \end{minipage}\hfill
  \begin{minipage}[t]{0.25\textwidth}
    \centering
    \includegraphics[width=\linewidth]{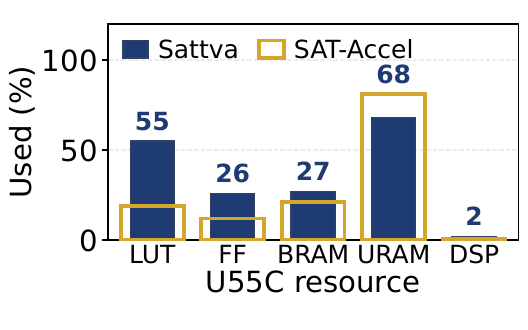}
    \Description{Bar chart of U55C resource utilization (LUT, FF, BRAM, URAM, DSP) for Sattva and SAT-Accel.}
    \caption{U55C resources of Sattva and SAT-Accel.}
    \label{fig:eval_fpga}
  \end{minipage}\hfill
  \begin{minipage}[t]{0.28\textwidth}
    \centering
    \includegraphics[width=\linewidth]{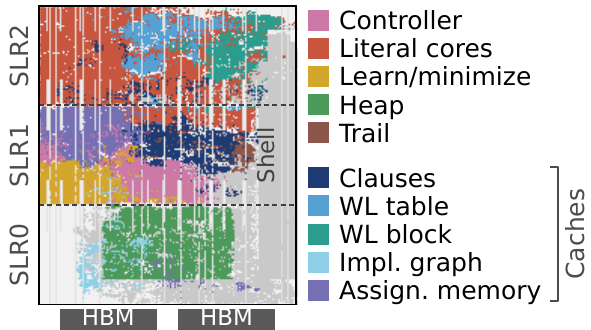}
    \Description{FPGA floorplan: the U55C's three SLRs with every logic and memory site coloured by the Sattva module placed on it, the Vitis shell in grey along the right edge, and the two HBM stacks below SLR0.}
    \caption{Floorplan of Sattva on the U55C at 206\,MHz.}
    \label{fig:eval_floorplan}
  \end{minipage}
\end{figure*}

\textbf{Implementation.}
We implement Sattva in RTL and build it on an AMD Alveo U55C FPGA card with 16\,GB of HBM.
We evaluate it on the FPGA rather than in a simulator, so every result runs the complete solver in hardware and includes every stall and interaction among its cores, caches, and memory.
It runs at 206\,MHz, below SAT-Accel's 230\,MHz on the same card, as it uses 2.8$\times$ the LUTs for greater memory parallelism (Figure~\ref{fig:eval_fpga}).
One die already has 92\% of its logic slices in use (Figure~\ref{fig:eval_floorplan}), so the design is hard to route, and we plan to move to a larger FPGA.
Table~\ref{tab:config} lists its run-time settings.
It has 8 literal cores of up to 32 threads each, and its search heuristics come in two \emph{heuristic presets}: the \emph{MiniSat preset} runs MiniSat's heuristics, and the \emph{Kissat preset} runs most of Kissat's.
In both evaluations, every SAT model is checked against the original formula, and every UNSAT verdict by its DRAT proof~\cite{wetzler2014drattrim}.

\textbf{Benchmarks and Metrics.}
We compare Sattva with the prior accelerators in Table~\ref{tab:solvers}, each on its own benchmarks: SATHard's 13 instances, SAT-Accel's 46, and the 14 SATLIB~\cite{satlib} datasets VeriSAT reports (excluding HOLE and BMC, whose published results conflict).
Table~\ref{tab:bench} gives the sizes of the last two.
Here Sattva runs only the MiniSat preset, the heuristics all three use, without Kissat's preprocessing or lucky passes.
We report its time as measured on the FPGA and, as in their papers, the mean of per-instance speedups.

\textbf{Prior FPGA Accelerators.}
Figure~\ref{fig:eval_accel} compares Sattva with each prior FPGA accelerator on that accelerator's own benchmarks.
Sattva is faster than every one, by \textbf{793$\times$} over SATHard, \textbf{4.6$\times$} over SAT-Accel, and \textbf{15$\times$} over VeriSAT.
Against SAT-Accel, it runs on the same U55C card, so the gain comes from the architecture.
It also beats the CPU solvers those papers timed.
On SAT-Accel's benchmarks, it is 454$\times$ faster than MiniSat and 7.8$\times$ faster than Kissat, and on SATLIB it is 3.4$\times$ faster than MiniSat.
VeriSAT times out on 19 SATLIB formulas and Sattva on none.
By geomean, Sattva also leads on every accelerator's benchmarks, by 218$\times$ over SATHard, 1.9$\times$ over SAT-Accel, and 6.4$\times$ over VeriSAT.
On over 5K instances from prior accelerators, even Sattva at 206\,MHz beats Kissat.

\section{3\,GHz Evaluation}
\label{sec:eval_3g}

The benchmarks of prior accelerators are small (Table~\ref{tab:bench}), and on them an accelerator's speedup over CPU solvers looks inflated.
Their instances need only a short search, so a CPU solver spends most of its few milliseconds outside the search, as in Kissat's initial preprocessing.
SAT Competition 2026 instances are orders of magnitude larger and need long searches, and many do not fit in the prior designs.
On them, even an FPGA with off-chip memory, like Sattva at 206\,MHz, falls well short of an optimized CPU solver at 3.5\,GHz, as SAT is latency-centric (Section~\ref{sec:characterization}) and needs a high clock.
We therefore project the FPGA results to 3\,GHz, below the CPU's clock.\looseness=-1

\textbf{Sattva at 3\,GHz.}
Synthesized in Samsung 8\,nm, our target technology, Sattva meets timing at 3\,GHz (Section~\ref{sec:area}).
We convert only the cycles the accelerator takes on the FPGA to time at 3\,GHz.
Memory does not get faster in this projection.
A throttle in front of the HBM counts accelerator cycles.
It holds memory to a 100\,ns latency and 14.4\,GB/s per pseudo-channel at any target clock, which at 3\,GHz is 300 cycles per access and 4.8\,B per cycle.
Sattva runs the Kissat preset (Table~\ref{tab:config}), and the host runs Kissat's preprocessor, whose time we add as measured, on average 5\% of an instance's time.
Kissat's lucky passes~\cite{kissat24}, which try simple fixed assignments before the search (e.g., every variable false, in forward or backward order), run directly in the existing propagation engine.
Sattva's time, like the CPU times, excludes parsing.

\textbf{CPU Solvers.}
MiniSat 2.2~\cite{minisat} and Kissat 4.0.4~\cite{kissat24} (Table~\ref{tab:solvers}) run with default options on an AMD EPYC 7773X (Zen~3, up to 3.5\,GHz, 96\,MB of L3 per 8-core chiplet), each solver alone on its chiplet so that it shares no cache.
We implement multi-threaded (MT) versions of both solvers to show why a CPU cannot exploit parallelism as Sattva does.
\textbf{MT} runs on the 16 threads of one chiplet, parallelized as Sattva is: 8 literals propagated at once, long watchlists split across threads, and up to 4 conflicts per round analyzed at once.
\textbf{Kissat matched} is Kissat with the techniques Sattva lacks switched off.

\textbf{Benchmarks and Metrics.}
We use \emph{SC26-100}: 100 random instances of the SAT Competition 2026 main track~\cite{satcomp}, the first 100 by file hash.
Its instances average 57$\times$ the clauses of SAT-Accel's (Table~\ref{tab:bench}).
Every solver gets 494\,s, which is what a 2\,h run on the 206\,MHz FPGA becomes at 3\,GHz, and which a cycle-level simulator would take weeks to cover.
For every solver, Sattva and the CPU solvers alike, each instance's time is the median of three runs.
We report instances solved and the geomean speedup over every instance either solver finishes within the budget, where the CPU solver runs up to 3600\,s and an unsolved instance counts as 3600\,s.

\subsection{Comparison with CPU Solvers}
\label{sec:eval_cpu}

Figure~\ref{fig:eval_cpu} shows that Sattva beats the best CPU solver on SAT Competition 2026 instances.
It does so even with smaller cache sizes, and its Kissat preset still lacks about 13 of Kissat's techniques, including inprocessing.
Sattva solves \textbf{49} instances in the 494\,s budget, against 36 for Kissat, including every instance Kissat solves.
On the other 13, Kissat needs 582 to 1696\,s and does not solve 2 of them within an hour.
On the instances either solver finishes, Sattva is \textbf{3.9$\times$} faster than Kissat (Figure~\ref{fig:eval_perinst}) and 41$\times$ faster than MiniSat.
On the instances both solve within the budget, it is still 2.6$\times$ faster than Kissat and 22$\times$ faster than MiniSat.
The speedup grows with difficulty, to \textbf{6.7$\times$} on instances that take either solver over 300\,s.
It comes from hardware, not heuristics.
Against Kissat matched, Sattva is \textbf{7.7$\times$} faster.
To project Sattva with all of Kissat's heuristics, we assume it would make as many decisions as Kissat, 1.87$\times$ fewer than now, and that each decision would speed up by 1.35$\times$, as Kissat's does over Kissat matched.
Its speedup would then become \textbf{9.9$\times$}, as the heuristics added so far need no serious area (such as controller changes, small memory-layout hooks, and reusing the propagation engine, which inprocessing could reuse too).

\subsection{Multi-Learn Pays Off in Hardware}
\label{sec:eval_ml}

Multi-learn pays off in hardware but not on CPU threads.
Figure~\ref{fig:eval_ml} turns it on and off in Kissat MT and in Sattva.
On both, it learns about 10\% more clauses per conflict round (extra learned), so the search needs fewer rounds, 0.76$\times$ in Kissat MT and 0.81$\times$ in Sattva (search rounds).
The two differ in the time per round (round time), which is wall time on the CPU and cycles in Sattva.
On CPU threads, finding the extra conflicts takes more slow propagation (Section~\ref{sec:eval_why}), and analyzing them another 8\% of each round, so a round takes 1.49$\times$ as long.
Sattva's cores propagate far faster, and its learn lanes analyze the conflicts at the same time, so a round takes only 5\% more cycles.
Multi-learn thus makes Kissat MT 1.13$\times$ slower but Sattva 1.18$\times$ faster (total time).\looseness=-1

\subsection{Where the Speedup Comes From}
\label{sec:eval_breakdown}

Each study below runs many configurations on the FPGA, so it uses a smaller set of SC26-100 instances.

\textbf{Ablation.}
Figure~\ref{fig:eval_ablation} turns Sattva's mechanisms on in order.
The base has one core, a heap with one request in flight, no prefetching, and one conflict per round, and it already includes the memory system of Section~\ref{sec:offchip}.
Eight cores give 2.50$\times$.
Over each previous step, 32 threads then add 1.05$\times$, the pipelined heap 1.13$\times$, prefetching 1.03$\times$, and multi-learn 1.18$\times$.
Prefetching adds little here because many of these instances have few cache misses.
The mechanisms work in two ways.
The hardware steps cut the cycles per round, and multi-learn instead cuts the number of rounds.
Sattva also keeps 6.9 off-chip reads in flight on average, 3.2$\times$ the base.

\textbf{Propagation Scaling.}
To isolate the propagation hardware from search, Figure~\ref{fig:eval_prop} measures the lucky passes, which make the same decisions in every configuration.
Eight literal cores run them 2.75$\times$ faster than one, and the gain grows with the formula, to 6.3$\times$ on the largest.
On the CPU, the same lucky passes are 2.0$\times$ slower than Sattva.
More threads per core add 3--4\% at every core count.

\begin{figure*}[t]
  \centering
  \includegraphics[width=\textwidth]{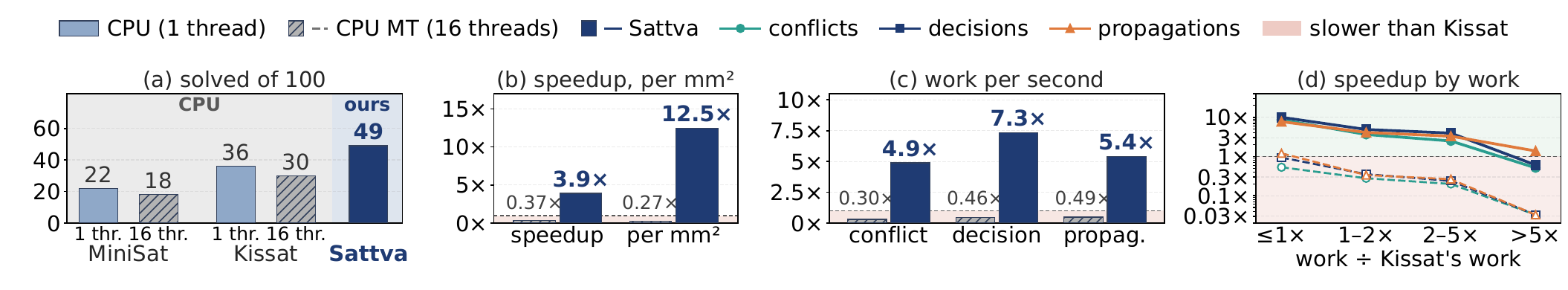}
  \Description{Four panels comparing one-thread CPU solvers, 16-thread CPU solvers parallelized as Sattva is, and Sattva: instances solved, speedup over Kissat as measured and per square millimeter, speedup by work relative to Kissat, and speedup per unit of work.}
  \caption{Sattva's parallelism slows down a CPU, while Sattva does several times Kissat's work per second. MT runs 16 threads parallelized as Sattva is. (a)~Instances solved. (b)~Speedup over Kissat, as measured and per mm$^2$. (c)~Work per second relative to Kissat. (d)~Speedup over Kissat, by work relative to Kissat's.}
  \label{fig:eval_why}
\end{figure*}

\textbf{Caches and Prefetching.}
Prefetching improves the cache hit rate on every instance that needs off-chip memory (Figure~\ref{fig:eval_cache}).
Each prefetcher helps where its structure misses (Section~\ref{sec:prefetch}).
Long watchlists, as in instances 11 and 79, miss on watchlist blocks, and following next-block pointers raises their hit rate by up to 10 percentage points.
Where most watchlists fit in the pre-watchers, as in 17 and 32, the watchlist heads miss instead, and prefetching them raises the table's hit rate by 10--15 percentage points.

\subsection{Area, Power, and Timing}
\label{sec:area}

We port Sattva to Samsung 8\,nm with Synopsys Design Compiler, and the only change to its RTL is mapping its memories to SRAM macros.
We validate 3\,GHz timing of the unchanged RTL by using the only SRAMs available to us, compiler macros that reach about 1\,GHz, as timing models for 3\,GHz SRAMs of the same size.
Each SRAM keeps its library timing except for the limits a 3\,GHz SRAM would not have: its minimum cycle time and clock pulse width are waived, and its clock-to-output is reduced to 262\,ps, the value of our fastest compiler SRAM.
With every clock at 3\,GHz at the typical-typical process corner, all logic meets timing, including every path into and out of the SRAMs.
Real 3\,GHz SRAMs may take slightly more latency per access, which Sattva tolerates, as its cores and threads keep many memory requests in flight and each off-chip access already takes 300 cycles.

\begin{table}[t]
\centering
\caption{On-chip memory, area, and power by module, post-synthesis in Samsung 8\,nm at 3\,GHz.}
\label{tab:area_power}
\footnotesize
\setlength{\tabcolsep}{3pt}
\renewcommand{\arraystretch}{1.0}
\begin{tabular*}{\columnwidth}{@{\extracolsep{\fill}}lrrr@{}}
\toprule
\textbf{Module} & \textbf{Memory} & \textbf{Area (mm$^2$)} & \textbf{Power (W)}\\
\midrule
Controller & -- & 0.26 & 0.06\\
Literal cores (8) & -- & 0.72 & 0.61\\
Learn/minimize & 1\,MB & 2.19 & 0.35\\
Heap & 1.6\,MB & 1.83 & 0.38\\
Trail window & 224\,KB & 0.23 & 0.03\\
Clause cache & 4\,MB & 4.10 & 0.77\\
Watchlist-table cache & 4\,MB & 3.94 & 0.53\\
Watchlist-block cache & 4\,MB & 3.94 & 0.58\\
Implication-graph cache & 2\,MB & 1.95 & 0.20\\
Assignment memory & 3.5\,MB & 6.17 & 0.46\\
\midrule
\textbf{Total} & \textbf{20.3\,MB} & \textbf{25.34} & \textbf{3.97}\\
\bottomrule
\end{tabular*}
\end{table}

Area is 25.34\,mm$^2$ with the existing SRAMs (Table~\ref{tab:area_power}), and the four caches take 55\% of it.
We estimate a CPU's area from its cores and caches~\cite{burd2022zen3, wuu2022vcache, locuza2022zen3}, without I/O, as for Sattva.
A single-thread solver gets one core and the 96\,MB L3 (80.7\,mm$^2$), over three times Sattva's area, and a 16-thread solver all eight cores and the L3 (109\,mm$^2$).
Power is 3.97\,W, from PrimeTime at 0.85\,V and 85\,$^\circ$C with each module's activity scaled to the FPGA's measured work rate.\looseness=-1

\subsection{Can SAT Solvers Be Parallelized on CPUs?}
\label{sec:eval_why}

Could a CPU exploit the parallelism that Sattva finds within one search?
The MT solvers are MiniSat and Kissat modified to apply Sattva's parallelism scheme on the 16 threads of one AMD EPYC chiplet.
Both MiniSat MT and Kissat MT solve fewer instances and run slower than one thread (Figure~\ref{fig:eval_why}a,b).
The parallel work is there, with 7 of 8 literals in flight on average.
But each literal takes 14$\times$ longer than in Kissat, with 2.2--2.8 failed atomic claims per literal, so Kissat MT propagates at only 0.49$\times$ Kissat's rate (Figure~\ref{fig:eval_why}c).
Sattva's cores instead share their data structures through the assignment memory and the caches, where an atomic claim is a single access.
Sattva also takes 3.2$\times$ less area than one CPU core with its L3, and this combines with its 3.9$\times$ speedup over Kissat to \textbf{12.5$\times$ per mm$^2$}, so the same silicon would run independent searches that much faster.

Figures~\ref{fig:eval_why}c and~\ref{fig:eval_why}d separate the hardware's speed from the search.
We measure a solver's work in conflicts, decisions, and propagations, and the three measures agree.
Sattva does 5--7$\times$ as much work per second as Kissat, or 6--8$\times$ per cycle, while Kissat MT does less than half (Figure~\ref{fig:eval_why}c).
Sattva's search, however, does more work than Kissat's, as it still lacks some of Kissat's heuristics, which brings its speedup down to 3.9$\times$.
On instances where it does no more work than Kissat, the ${\leq}1\times$ work-ratio group in Figure~\ref{fig:eval_why}d, Sattva is 8--10$\times$ faster, while Kissat MT reaches at most 1.2$\times$ there.
Once Sattva adopts Kissat's remaining heuristics, its search would match Kissat's, and its speedup would grow toward the 9.9$\times$ projected in Section~\ref{sec:eval_cpu}.\looseness=-1

\section{Related Work}

\textbf{CPU Solvers.}
Algorithmic advances dominate SAT solver improvements~\cite{timeleap20}.
MiniSat~\cite{minisat} introduced essential heuristics, and Kissat~\cite{kissat24} became the state of the art in 2020 with local search, target phases~\cite{cai2022better}, and random walks~\cite{zheng2022combining}.
For parallel SAT solving, portfolio solvers~\cite{manysat, balyo2015hordesat, sonobe2013portfolio} run independent solver instances with diversified heuristics, cube-and-conquer~\cite{zhang96, partition09, cubeconquer12} splits the search space into independent subproblems, and frameworks like PaInleSS~\cite{painless17, dpainless25} compose these strategies.
All of them parallelize across searches, as general-purpose hardware lacks the lightweight synchronization to parallelize within one (Section~\ref{sec:eval_why}).
Sattva parallelizes within a single search, so it complements them: each portfolio member or subproblem can run on its own Sattva instance, which we leave for future work.\looseness=-1

\textbf{Early Hardware Accelerators.}
Early approaches directly compiled CNF problem instances into custom circuits~\cite{Abramovici99, Zhong98}, but synthesis time and scalability became prohibitive.
Later work accelerated propagation as coprocessors~\cite{hallar10, hwbcp21, thong13, davis08, yuan12}. The coprocessor-only architecture achieves high throughput but suffers from significant CPU-accelerator communication overhead and underutilization caused by irregular workloads.

\textbf{Standalone Hardware Solvers.}
Standalone accelerators~\cite{gulati08, gulati09, safar11, sathard19} first implemented the CDCL solver, improving performance but scaling only to tens of thousands of clauses.
More recently, SAT-Accel~\cite{sataccel} implements a full MiniSat-like FPGA solver with the most comprehensive hardware heuristics to date.
However, its parallelism relies on on-chip memory and forgoes two-watched literals, limiting scalability to large, long-running instances.
VeriSAT~\cite{verisat} implements the two-watched literal scheme with phase saving, VSIDS, and LBD-based restart, but it also relies on on-chip memory and does not parallelize over clauses.\looseness=-1

\textbf{GPU and ML Approaches.}
\emph{No complete, standalone GPU solver is competitive}; recent efforts accelerate subroutines.
ParaFROST~\cite{parafrost} offloads inprocessing, GpuShareSat~\cite{gpusharesat} accelerates clause sharing between CPU threads running CDCL, and FastFourierSAT~\cite{fastfouriersat} uses GPU-parallel FFT for local search.
Machine learning yields neural solvers that predict satisfying assignments~\cite{neurosat,dgdagrnn,querysat,deepsat,satformer} and learned heuristics for CDCL solvers~\cite{neurocore, satformer, graphqsat,neuroback}.
Both GPU and ML approaches are orthogonal to Sattva: the former accelerate specific heuristics, while the latter enhance heuristic quality, but neither accelerates the core CDCL loop.\looseness=-1

\textbf{In-Memory and Near-Memory SAT ASICs.}
In-memory SAT ASICs span digital compute-in-memory~\cite{xie2023snapsat,shim2024vipsat,wu2025skadi,wu2026camcim}, analog crossbar and oscillator designs~\cite{chang2022cicc,su2025jssc,dikopoulos2025oscsat,wormald2026medusa,kim2023presto,bhattacharya2026pcimsat}, and CMOS Ising machines~\cite{su2024flexspin,cilasun2025nature,cilasun2024scisat,ren2026pnfree}.
These works target small instances (${\leq}250$~variables) and primarily explore emerging memory technologies, making them not directly comparable to Sattva.

\section{Conclusion}
We presented Sattva, a hardware-algorithm co-designed architecture that makes CDCL, long treated as sequential, parallel and scalable.
It lays a foundation for SAT accelerators on real workloads: it runs complete CDCL with capacity bounded only by off-chip memory, adopts new heuristics through small hooks, and its parallelism changes which algorithms pay off.
Measured on an FPGA, Sattva beats every prior accelerator on that accelerator's own benchmarks, and per cycle it does 6--8$\times$ as much search work as a CPU core.
Projected to 3\,GHz, it solves 49 of 100 SAT Competition 2026 instances, where Kissat solves 36, and is 4$\times$ faster than Kissat, a gain that SAT solvers' average improvement of 4.6\% per year would take three decades to reach.
Kissat's remaining techniques and a silicon prototype are future work.\looseness=-1

\begin{acks}
The authors used generative AI tools, including large language models, to polish the writing of this paper and to generate portions of the code used in the experiments.
The authors reviewed and edited all such output and take full responsibility for the paper, the code, and the reported results.
\end{acks}

\bibliographystyle{ACM-Reference-Format}
\bibliography{refs}

\end{document}